\documentclass[sigconf]{aamas}

\usepackage{balance} 
\usepackage{xcolor}
\usepackage{amsmath}
\usepackage{graphicx}
\usepackage{algorithm}
\usepackage{algpseudocode}
\usepackage{cleveref}

\newcommand{\BR}{\textbf{BR}}
\newcommand{\KL}{\mathrm{KL}}

\usepackage{xcolor}

\usepackage[normalem]{ulem}

\DeclareMathOperator*{\argmax}{\arg\!\max}

\newtheorem{theorem}{Theorem}
\newtheorem{assumption}[theorem]{Assumption}
\crefname{assumption}{assumption}{assumptions}
\Crefname{assumption}{Assumption}{Assumptions}
\crefname{lemma}{lemma}{lemmas}
\Crefname{lemma}{Lemma}{Lemmas}

\newtheorem*{restatedresult}{\restatedresultheading}
\newenvironment{restatement}[2]{%
  \def\restatedresultheading{#1~\ref{#2}}%
  \begin{restatedresult}%
}{\end{restatedresult}}

\makeatletter
\gdef\@copyrightpermission{
  \begin{minipage}{0.2\columnwidth}
   \href{https://creativecommons.org/licenses/by/4.0/}{\includegraphics[width=0.90\textwidth]{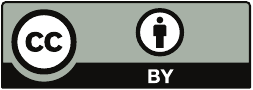}}
  \end{minipage}\hfill
  \begin{minipage}{0.8\columnwidth}
   \href{https://creativecommons.org/licenses/by/4.0/}{This work is licensed under a Creative Commons Attribution International 4.0 License.}
  \end{minipage}
  \vspace{5pt}
}
\makeatother

\setcopyright{ifaamas}
\acmConference[AAMAS 2027]{Proc.\@ of the 26th International Conference
on Autonomous Agents and Multiagent Systems (AAMAS 2027)}{3--7 May 2027}{Hanoi, Vietnam}{M.~Baldoni, F.~Fang, W.~Yeoh, N.~Yorke-Smith (eds.)}
\copyrightyear{2027}
\acmYear{2027}
\acmDOI{}
\acmISBN{}

\acmSubmissionID{2878}

\submissionType{Research Paper Track}

\title[]{Flow Magnetic Mirror Descent for Continuous Zero-Sum Markov Games}

\author{Tyler Becker}
\affiliation{
  \institution{University of Colorado Boulder}
  \city{Boulder}
  \country{United States}}
\email{tyler.becker-1@colorado.edu}

\author{Zachary Sunberg}
\affiliation{
  \institution{University of Colorado Boulder}
  \city{Boulder}
  \country{United States}}
\email{zachary.sunberg@colorado.edu}

\begin{abstract}
We propose flow magnetic mirror descent (Flow MMD), an approach for learning policies in continuous-space two-player zero-sum Markov games. 
In single-agent Markov decision processes, optimizing over the space of deterministic policies is sufficient, and policy stochasticity is merely a means for exploration. In games, multi-modal stochastic policies may be \emph{required} at equilibrium, and policy search restricted to deterministic or Gaussian policies often yields exploitable policies.
The existing form of magnetic mirror descent is designed for games with \emph{discrete} action spaces, thereby making application to continuous-action games unclear. 
We employ normalizing flows to capture flexible, potentially multimodal strategies. For continuous-action two-player zero-sum normal-form games, we bound distance to Nash in terms of regularization strength and distance to an entropy-regularized equilibrium. We empirically compare flow and Gaussian policy representations in continuous-action two-player zero-sum games using head-to-head evaluation and estimated exploitability. On these continuous-action normal-form and Markov games, flow policies outperform Gaussian policies in head-to-head evaluation and achieve lower estimated exploitability, indicating that normalizing flows are a viable architecture for learning mixed-strategy equilibria in continuous-space games.
\end{abstract}


\newcommand{\BibTeX}{\rm B\kern-.05em{\sc i\kern-.025em b}\kern-.08em\TeX}

\begin{document}




\maketitle 


\section{Introduction} \label{sec:intro}

A game is a formalism in which multiple players pursue objectives that may conflict. This work focuses on solving fully continuous state-and-action two-player zero-sum Markov games. In single-agent problems such as Markov decision processes (MDPs) or partially observable MDPs (POMDPs), where strategic uncertainty about other players' strategies is not a concern, a pure strategy suffices for optimality under standard assumptions. In games, however, a pure strategy may be insufficient. Especially in adversarial games, one must consider how badly an opponent could exploit a known strategy. Addressing this concern may require a \emph{mixed} strategy: a distribution over pure strategies. A predictable pure strategy may invite a targeted response, while judicious randomization can limit exploitation.

However, stochasticity alone is insufficient; the distribution must be chosen carefully. In finite discrete-action settings, a categorical distribution can represent any distribution over the action space. In a continuous-action setting, choosing a sufficiently expressive policy representation is less straightforward. One might use a Gaussian, as is common in single-agent solvers, but the Gaussian family may be unable to capture a game's equilibrium distribution. A policy may need a multimodal structure or shape that cannot be represented by a Gaussian.

Prior work learns mixed strategies in continuous-action games using sparse support-based methods~\cite{lanctot2017psro} and expressive generative policy representations\cite{martin2023continuous}. We build on this work by combining flexible continuous policy distributions with magnetic mirror descent through a method we call flow magnetic mirror descent (Flow MMD).

Flow MMD introduces a sample-based formulation of the magnetic mirror descent objective~\cite{sokota2022unified} and represents policy distributions using conditional normalizing flows~\cite{kobyzev2020normalizing,winkler2019conditionalflows}. MMD combines reward maximization with regularization toward a reference magnet policy and the previous policy iterate. For MMD, an expressive policy representation must also support tractable density evaluation for the KL regularization terms, which is precisely the advantage offered by normalizing flows.

Across the studied continuous-action normal-form and Markov games, Flow MMD achieves lower estimated exploitability than Gaussian MMD and favorable head-to-head performance against Gaussian MMD policies.

We make four contributions:
\begin{enumerate}
  \item A continuous-action MMD objective and its sample-based policy-optimization formulation.
  \item Flow MMD: a method that combines state-conditioned normalizing flows with a sample-based MMD formulation to learn policies in continuous-action Markov games.
  \item We establish bounds relating entropy-regularized equilibria to approximate Nash solutions in continuous-action games. These bounds quantify the effects of regularization strength and quantal response equilibrium approximation error.
  \item An empirical study demonstrating the benefits of Flow MMD over Gaussian MMD on the continuous-action normal-form and Markov games studied.
\end{enumerate}
\newpage

\section{Background} \label{sec:background}
The Markov game is a decision-making formalism for problems where multiple players make decisions sequentially to maximize their individual objectives~\cite{albrecht2024marl, kochenderfer2022dmu}; it generalizes the MDP to more than one decision maker. A particular MG instance is defined by the 6-tuple $(\mathcal{N}, \mathcal{S}, \mathcal{A}, r, T, \gamma)$, where $\mathcal{N}$ is the set of all players ($i \in \mathcal{N}$) playing the game. $S$ is the set of possible joint states the players can occupy; $\mathcal{A}$ is the cartesian product of $\mathcal{A}_i$ where $\mathcal{A}_i$ is a set of player $i$'s actions. $T$ is a joint state transition function that where $T(s' | s, a)$ denotes the conditional probability of transitioning to joint state $s' \in \mathcal{S}$ when starting from joint state $s \in \mathcal{S}$ and taking joint action $a \in \mathcal{A}$. $r^i(s, a)$ is the scalar reward function for player $i$, given state $s$ and joint action $a$, and finally $\gamma \in [0,1)$ is the discount factor that dictates the degree to which one weighs short-term over long-term rewards.

One particularly important taxonomic feature for MGs is the relationship between the players' reward functions. In \emph{cooperative} games, all players have the same reward function, $r^i(s, a) = r^j(s, a)$ for all $i$ and $j$. In a two player \emph{zero-sum} game, the reward functions of the two players are directly opposed and add to zero, $r^1(s, a) = -r^2(s, a)$. When there are no restrictions on the reward function, the term \emph{general-sum} is used to contrast with cooperative, zero-sum, or other special classes. This work focuses specifically on the two-player zero-sum case.

A policy for player $i$, $\pi^i : \mathcal{S} \rightarrow \Delta(\mathcal{A}_i)$, is a mapping from states to a distribution over that player's actions. We use $-i$ to denote ``all players \emph{except} player $i$''

Player $i$'s objective is to choose a policy to maximize their utility or value ($V$) starting from states sampled from distribution $b_0$,
\begin{equation}
    V^i(\pi) = \mathbb{E}_{\pi}
    \left. \left[
        \sum_{t=0}^\infty \gamma^t r^i(s_t, a_t)
    \right\vert s_0 \sim b_0, a_t \sim \pi(s_t)\right]\,.
\end{equation}

We use $\pi^i$ for player $i$'s policy and $V^i(\pi)$ for its expected whole-game payoff. In a normal-form game, $\pi^i$ is an action distribution and
\[
V^i(\pi)=\mathbb E_{a\sim\pi}[u^i(a)],
\]
where $u^i(a)$ is the fixed payoff for joint action $a$. Normal-form games describe a single simultaneous decision by each player; their action spaces may be discrete or continuous. In a Markov game, $\pi^i(\cdot\mid s)$ is a state-conditioned action distribution and $V^i(\pi)$ is the expected discounted return defined above. We distinguish these whole-game values from the action-value feedback used in individual MMD updates.

Since this objective depends on the joint policy $\pi$, and the reward functions for individual players may not align with each other, MGs generally can not be solved by unilaterally trying to maximize each player's utility independently (a best response), as increasing one player's utility may decrease another's and vice versa.

Mathematically, a best response for player $i$ is a policy that greedily maximizes player $i$'s utility with all other players' policies held constant. With $\pi^{-i}$ fixed, player $i$ faces an ordinary MDP, in which it acts as a single agent:
\[
\BR(\pi^{-i}) \in \argmax_{\pi^i} V^i(\pi^i, \pi^{-i}) \, .
\]

Instead of greedy individual utility maximization, there exist a variety of solution concepts, the most common of which and the one adopted in this paper is the Nash equilibrium~\cite{nash1950equilibrium}. A joint policy constitutes a Nash equilibrium if all players' policies are best responses; a fixed point wherein no player has any unilateral incentive to deviate i.e. 
\[
V^i(\pi^i, \pi^{-i}) \ge V^i(\pi^{i\prime}, \pi^{-i}) \, \forall \pi^{i\prime}, i \in \mathcal{N} .
\]

Player $i$'s incentive to deviate $\delta^i$ is the difference between the utility attained with the current policy $\pi$ and the utility achieved by greedily maximizing player $i$'s utility keeping all other players' policies constant:
\begin{equation}\label{eq:dev-incentive}
\delta^i(\pi) = V^i(\mathbf{BR}^{i}(\pi^{-i}), \pi^{-i}) - V^i(\pi)\,.
\end{equation}

A useful scalar metric for measuring the distance of a joint policy to a Nash equilibrium is then the sum over players' deviation incentives, referred to as the \emph{Nash gap} or \textsc{NashConv}~\cite{lockhart2019exploitabilitydescent}:
\begin{equation} \label{eq:nashconv}
  \textsc{NashConv}(\pi) = \sum_{i \in \mathcal{N}} 
  \delta^i(\pi)\,.
\end{equation}

\textsc{NashConv}$(\pi)$ (also known as the Nikaido-Isoda objective~\cite{nikaido1955note}) is a nonnegative quantity that, when zero, indicates that $\pi$ is a joint policy that constitutes a Nash equilibrium because none of the players having any incentive to unilaterally deviate. Similar metrics like exploitability~\cite{davis2014response} and average deviation incentive~\cite{gemp2021adidas} exist, but are found by normalizing by the number of players i.e. $\textsc{NashConv}(\pi) / |\mathcal{N}|$. These concepts are all closely related to the concept of an $\epsilon$-Nash equilibrium, where an $\epsilon$-Nash stipulates $\delta^i(\pi) \le \epsilon$ for all players $i$.

For two-player zero-sum (2p0s) games, a Nash equilibrium strategy $\pi^*$ is equivalent to the concept of a minimax or maximin strategy~\cite{schmid2021search}:
\begin{equation}
  \pi^{i\ast} \in \argmax_{\pi^i} \min_{\pi^{-i}} V^i(\pi^i, \pi^{-i})\, .
\end{equation}

Deviation incentives also quantify robustness to an opponent's policy in two-player zero-sum games. Because one player's gain is exactly the other's loss, an $\epsilon$-Nash equilibrium ensures that, when either player holds its policy fixed, any change in the opponent's policy can reduce its utility by at most $\epsilon$ relative to the equilibrium profile. At an exact Nash equilibrium, each player's policy therefore guarantees at least the game value against every opponent policy, regardless of whether the opponent acts optimally. Unlike in general-sum games, where a Nash equilibrium need not protect a player from losses caused by another player's deviation, a Nash equilibrium policy in a 2p0s game guarantees at least the game value against \emph{all} opponent strategies, motivating our focus on this setting.

For a two-player zero-sum normal-form game, write $u=u^1=-u^2$ and $u(x,y)=\mathbb E_{a^1\sim x,a^2\sim y}[u(a^1,a^2)]$ for the expected payoff under mixed strategies $x,y$.
Another solution concept for games is the quantal response equilibrium (QRE)~\cite{mckelvey1995qre}, where instead optimizing solely over payoffs, players optimize over a modified objective including concave regularization functions $g$ with regularization temperature $\alpha$:
\begin{equation} \label{eq:qre}
  V^*_\alpha = \max_x\min_y \alpha g(x) + u(x,y) -\alpha g(y) \, .
\end{equation}
Should one take $g$ to be Shannon entropy, the equilibrium becomes the solution is known as a logit QRE.

While a QRE is not generally equivalent to a Nash solution and does not offer the same guarantees of yielding unexploitable policies, the regularization yields a convex-concave objective that becomes easier to solve than the unregularized with gradient-based methods, and admits last-iterate algorithmic convergence~\cite{sokota2022unified}, where the unregularized version generally requires average iterate methods e.g. with some variation of regret minimization in the normal form~\cite{hart2000regretmatching} or counterfactual regret minimization in the extensive form~\cite{zinkevich2007cfr}.

\section{Related Work} \label{sec:related-work}

A vast body of work aims to solve the single-agent variant of Markov games: Markov Decision Processes (MDPs). In standard unregularized MDPs, deterministic policies suffice for optimality, so stochasticity is often introduced primarily for exploration. Continuous-action methods commonly use either deterministic policies with added exploration noise~\cite{lillicrap2015ddpg} or parameterized Gaussian policies~\cite{schulman2015trpo,schulman2017ppo}, whose variance can decrease as learning progresses. Entropy-regularized methods such as SAC explicitly reward stochasticity to promote exploration and improve learning stability~\cite{haarnoja2018sac}. In games, however, stochasticity can be essential to the solution itself: even without entropy regularization, an equilibrium policy may need to randomize to prevent exploitation by an opponent.

Similar related methods are established in the literature that extend these single-agent deep RL methods to multi-agent systems (MARL)~\cite{lowe2017maddpg,yu2022mappo}. However, these MARL methods typically reduce to a form of simultaneous gradient ascent over each player's objective as a sort of differential form of iterated best response. Under certain conditions, such as the game possessing a pseudoconcave potential or being strongly monotone, simultaneous gradient ascent does indeed converge to at least a local Nash equilibrium~\cite{mertikopoulos2019learning,mazumdar2020gradient}. However, these conditions do not hold in general, and simultaneous gradient ascent can cycle rather than converge to a Nash equilibrium~\cite{mazumdar2020gradient}.

A prominent example of this instability arises in the training of generative adversarial networks (GANs)~\cite{goodfellow2020generative}. In the original GAN formulation, a generator seeking to synthesize realistic images and a discriminator seeking to distinguish real from generated images play a zero-sum game, in which simultaneous gradient updates can produce unstable training dynamics~\cite{mazumdar2020gradient}. Motivated in part by these difficulties, substantial work studies equilibrium computation in static continuous-action games~\cite{wang2022exponentially,domingo2020mean}, including methods specifically developed for GANs~\cite{hsieh2019finding}.

\begin{sloppypar}
Beyond static continuous-action games, work on imperfect-information extensive-form games has often focused on deep learning methods that converge to Nash solutions in the average iterate~\cite{schmid2023student,mcaleer2022escher,brown2019deep}. However, these average iterate algorithms incur the computational burden of needing to average over the history of all generated strategy iterates. More recent work focuses on \emph{last-iterate} convergence in extensive form games~\cite{sokota2022unified,perolat2021poincare}, circumventing the need for learning the average strategy and aligning more with the established body of single-agent policy gradient work~\cite{rudolph2026reevaluating}, leading to superhuman performance in extremely large games such as Stratego~\cite{sokota2025ataraxos,perolat2022deepnash}.
\end{sloppypar}

While there exists some work on solving general continuous-action two-player zero-sum games~\cite{martin2023continuous}, the work is restricted again to simultaneous gradient ascent which is generally known to diverge, as demonstrated by the difficulty in training GANs.

Alongside these advances in game-solving algorithms, a body of single-agent work considers more expressive policy distributions for exploration, using normalizing flows~\cite{ward2019improving} and, more recently, flow matching~\cite{zhou2026truncated,mcallister2026flow,lipman2022flow}. These methods transform random noise into expressive action distributions, motivating their use in continuous-action games, where such distributions can be necessary to represent equilibrium strategies.

\begin{figure*}[t]
  \centering
  \includegraphics[width=\textwidth]{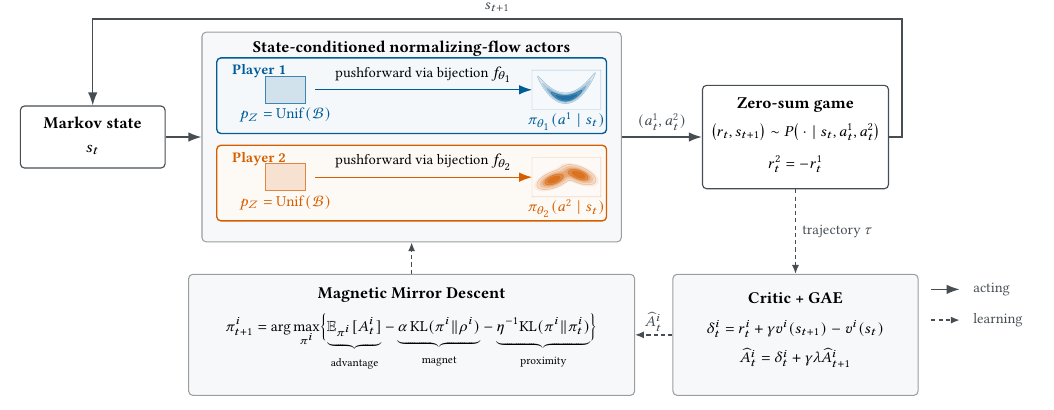}
  \Description{Actor-critic loop for a continuous-action zero-sum Markov game. Two state-conditioned normalizing flows push a uniform base density to a banana-shaped policy density and a two-mode Gaussian-mixture-shaped policy density. A player-indexed value estimate supplies GAE under a continuing-episode assumption. The Magnetic Mirror Descent equation groups expected advantage, KL attraction to a magnet distribution, and a proximal KL penalty; a sampled clipped surrogate trains the flow actors.}
  \input{figures/flow-mmd-overview/continuous_mmd_actor_critic_caption}
  \label{fig:continuous-mmd-actor-critic}
\end{figure*}

\section{Flow MMD}

Flow MMD combines a sample-based continuous-action MMD update with conditional normalizing-flow policies. We first derive an objective that can be estimated from samples of the current joint policy, then introduce a policy representation that supports the sampling and density evaluations required to optimize it.

\subsection{Continuous-Action MMD}

We formulate MMD as an update of an action distribution at a fixed decision state. For a normal-form game, let $u^i(a)$ denote player $i$'s fixed payoff for joint action $a$. For a Markov game, let
\[
Q^{\pi,i}(s,a) = r^i(s,a) + \gamma\mathbb{E}_{s'\sim T(\cdot\mid s,a)}v^{\pi,i}(s'),
\]
where $v^{\pi,i}(s)=\mathbb{E}_{a\sim\pi(\cdot\mid s)}Q^{\pi,i}(s,a)$. Holding the current joint policy $\pi_t$ fixed, define player $i$'s action-value feedback by
\[
q_t^i(s,a^i) = \mathbb{E}_{a^{-i}\sim\pi_t^{-i}(\cdot\mid s)}
\left[Q^{\pi_t,i}(s,a^i,a^{-i})\right].
\]
For normal-form games, the corresponding feedback is
\[
q_t^i(a^i) = \mathbb{E}_{a^{-i}\sim\pi_t^{-i}}
\left[u^i(a^i,a^{-i})\right].
\]
Thus $q_t^i$ always denotes the feedback used in the update; $u^i$ and $Q^{\pi,i}$ distinguish the fixed payoff from the policy-dependent continuation value.

MMD updates the action distribution at each state according to
\begin{equation} \label{eq:mmd-argmax-update}
\begin{aligned}
\pi_{t+1}^i(\cdot\mid s) \in \argmax_{\pi^i}\Big\{
&\mathbb E_{a^i\sim\pi^i(\cdot\mid s)}[q_t^i(s,a^i)]\\
&-\alpha\KL(\pi^i(\cdot\mid s)\|\rho^i(\cdot\mid s))\\
&-\eta^{-1}\KL(\pi^i(\cdot\mid s)\|\pi_t^i(\cdot\mid s))\Big\},
\end{aligned}
\end{equation}
for every player $i$, where $t$ indexes policy updates, $\rho^i$ is a magnet policy, and $\eta$ acts as a learning rate. Effectively, the update locally encourages increasing value, while staying close to the magnet $\rho$, and also not deviating too far from the previous policy iterate. Often, the magnet is chosen to be a uniform distribution, making the magnet penalty analogous to an entropy bonus. The maximization is over player $i$'s action distribution at the fixed state $s$. Normal-form games are the single-decision special case, for which we omit state conditioning. In the following local derivation, we fix $s$ and abbreviate $\pi^i(\cdot\mid s)$, $\rho^i(\cdot\mid s)$, and $q_t^i(s,\cdot)$ as $\pi^i$, $\rho^i$, and $q_t^i$, respectively. We use the behavioral form of MMD proposed by \citet{sokota2022unified}, which updates action distributions at each decision state using action-value feedback.

We extend the discrete-action update to continuous action distributions. The analytical solution to \cref{eq:mmd-argmax-update}, with state conditioning suppressed, is
\begin{equation} \label{eq:analytical-mmd-update}
\begin{aligned}
\pi^i_{t+1}(a^i) &= \frac{h_t^i(a^i)}{\int_{\mathcal A_i}h_t^i(b)\,db},\\
h_t^i(a^i) &= \left[\pi_t^i(a^i)\rho^i(a^i)^{\alpha\eta}
\exp(\eta q_t^i(a^i))\right]^{\frac{1}{1+\alpha\eta}}.
\end{aligned}
\end{equation}
The normalization reduces to a sum in discrete action spaces, but generally requires an intractable integral in continuous action spaces.

\subsection{Sampled MMD Objective}

Holding the current joint policy $\pi_t$ fixed, define the advantage
\begin{equation} \label{eq:advantage}
  A_t^i(a^i) = q_t^i(a^i) - v_t^i,
  \qquad v_t^i = \mathbb{E}_{a^i \sim \pi_t^i}[q_t^i(a^i)] .
\end{equation}
Since every candidate policy integrates to one, subtracting the fixed baseline $v_t^i$ changes the objective by a constant and preserves its maximizer. Thus the MMD objective is
\begin{equation} \label{eq:mirror-objective}
\begin{aligned}
  J_t^i(\pi^i) = \mathbb{E}_{a^i \sim \pi^i}[A_t^i(a^i)]
  - \alpha \KL(\pi^i \| \rho^i) - \eta^{-1}\KL(\pi^i \| \pi_t^i).
\end{aligned}
\end{equation}

To estimate \cref{eq:mirror-objective} using samples from $\pi_t$, assume absolute continuity $\pi^i \ll \pi_t^i$ and $\pi^i \ll \rho^i$, with the terms below integrable, and define the likelihood ratio
\begin{equation}
  w_t^i(a^i) = \frac{\pi^i(a^i)}{\pi_t^i(a^i)} .
\end{equation}
The change-of-measure identity $\mathbb{E}_{\pi^i}[f] = \mathbb{E}_{\pi_t^i}[w_t^i f]$ yields the exact equality
\begin{equation} \label{eq:importance-mirror-objective}
  J_t^i(\pi^i) = \mathbb{E}_{a^i \sim \pi_t^i}\Bigg[
  w_t^i(a^i)\Bigg( A_t^i(a^i)
  - \alpha\log\frac{\pi^i(a^i)}{\rho^i(a^i)} - \eta^{-1}\log w_t^i(a^i)\Bigg)\Bigg] .
\end{equation}

To fit a shared state-conditioned policy, restore the state argument and define the training objective
\begin{equation}
  \mathcal J_t^i(\pi^i) = \mathbb E_{s\sim d_t}[J_t^i(\pi^i;s)],
\end{equation}
where $J_t^i(\pi^i;s)$ is the local objective in \cref{eq:mirror-objective} with state conditioning restored, and $d_t$ is the state sampling distribution held fixed during the update. In particular, $v_t^i(s)=\mathbb E_{a^i\sim\pi_t^i(\cdot\mid s)}[q_t^i(s,a^i)]$, $A_t^i(s,a^i)=q_t^i(s,a^i)-v_t^i(s)$, and $w_t^i(s,a^i)=\pi^i(a^i\mid s)/\pi_t^i(a^i\mid s)$.

For samples $s_k\sim d_t$, $a_k\sim\pi_t(\cdot\mid s_k)$, let $\widehat A_k^i$ satisfy $\mathbb E[\widehat A_k^i\mid s_k,a_k^i]=A_t^i(s_k,a_k^i)$, and write $w_{t,k}^i=w_t^i(s_k,a_k^i)$. The sample-average objective is
\begin{equation} \label{eq:sampled-mirror-objective}
\begin{aligned}
\widehat{\mathcal J}_t^i(\pi^i) = \frac{1}{N}\sum_{k=1}^N w_{t,k}^i\Bigg[
&\widehat A_k^i - \alpha\log\frac{\pi^i(a_k^i\mid s_k)}{\rho^i(a_k^i\mid s_k)}\\
&-\eta^{-1}\log w_{t,k}^i\Bigg].
\end{aligned}
\end{equation}

For each fixed candidate policy, this estimator is unbiased under the conditional support and integrability assumptions. Joint sampling estimates the opponent expectation directly; no opponent likelihood ratio is required because opponents remain fixed at $\pi_t^{-i}(\cdot\mid s)$. No state likelihood ratio is required because $d_t$ is fixed; $\mathcal J_t^i$ is a surrogate under this sampling distribution. We optimize this empirical objective over a parameterized policy family, holding sampled states and actions, advantage estimates, and behavior-policy densities fixed. Its payoff term is the likelihood-ratio advantage surrogate used in proximal policy optimization (PPO)~\cite{schulman2017ppo}. For normal-form games, omit $s_k$ and the expectation over $d_t$.

\subsection{Conditional Normalizing-Flow Policies}

The sampled MMD objective (\cref{eq:sampled-mirror-objective}) requires evaluating both the candidate and previous policy densities at actions sampled from the previous policy. Therefore, we want a policy representation that combines expressive action distributions with tractable sampling and density evaluation. We use conditional normalizing flows to meet these requirements.

A normalizing-flow policy generates an action by transforming a sample from a simple base distribution through a learned invertible map. Conditioning this map on the state allows the policy's action distribution to vary across the state space. For each player $i$, let $z \sim p_Z$ and define
\[
a^i = g_{\theta^i}(z;s)\,,
\]
where $g_{\theta^i}(\cdot;s)$ is an invertible differentiable transformation from the latent space $z$ to the action space for each fixed state $s$. For the purpose of this paper, we take $p_Z$ to be a uniform distribution over a box matching the dimensionality of the corresponding action space. Writing its inverse as $f_{\theta^i}(\cdot;s)$, the policy density is given by the change of variables formula:
\begin{equation} \label{eq:change-of-variables}
\pi_{\theta^i}^i(a^i | s) =
p_Z \left(f_{\theta^i}(a^i;s)\right)
\left|
\det D_{a^i}f_{\theta^i}(a^i;s)
\right|.
\end{equation}
The inverse identifies the latent sample corresponding to an action. This gives the density evaluations needed for the likelihood ratios and KL terms in the MMD objective. For NFGs we omit the state argument. This construction follows the standard normalizing-flow formulation~\cite{kobyzev2020normalizing}, and its conditional extension~\cite{winkler2019conditionalflows}.

We implement this transformation using conditional rational-quadratic spline coupling layers~\cite{durkan2019spline}. Each layer leaves one group of coordinates unchanged and transforms the remaining coordinates using monotonic splines. A neural network takes the unchanged coordinates and the state as inputs and produces the spline parameters. Because the unchanged coordinates remain available during inversion, the spline transformations can be inverted directly; the coupling structure also makes the determinant in \cref{eq:change-of-variables} relatively inexpensive to compute. This process is outlined in \cref{alg:coupling-layer}.

\begin{algorithm}[t]
\caption{State-conditioned coupling layer}
\label{alg:coupling-layer}
\begin{algorithmic}[1]
\Require latent $z \in \mathbb{R}^D$, state $s$, split index $d$
\State $z_{1:d-1},\, z_{d:D} \gets z$ \Comment{split the input}
\State $\varphi \gets \textbf{NN}_\theta([s,\, z_{1:d-1}])$ \Comment{conditioner}
\State $a_{1:d-1} \gets z_{1:d-1}$ \Comment{identity on the passthrough half}
\For{$i = d, \dots, D$}
  \State $a_i \gets g_{\varphi_i}(z_i)$ \Comment{invertible spline parameterized by $\varphi_i$}
\EndFor
\State \Return $a = [a_{1:d-1},\, a_{d:D}]$
\end{algorithmic}
\end{algorithm}

For this change-of-variables construction, the action transformation \emph{must} be bijective and invertible as well as allow for the tractable computation of a Jacobian determinant. The conditioning network itself need not be invertible, because it only supplies the spline parameters.

\subsection{Relation to Nash Equilibria}

We next characterize how entropy-regularized equilibria relate to Nash equilibria in continuous-action games. For two-player zero-sum normal form games, we bound the deviation incentives of an entropy regularized QRE in terms of regularization strength $\alpha$ and the regularity of the payoffs. We then extend this bound to policies that approximate QREs, measuring approximation error through the Bregman divergence induced by negative entropy. Together, these results quantify how regularization and approximation error affect the quality of an approximate Nash solution by the \textsc{NashConv} metric. The proofs for all theoretical results are left to the supplementary material.

\begin{assumption}[Game and bounded payoffs]
\label[assumption]{ass:bounded-game}
We consider a two-player zero-sum normal-form game with
measurable payoff $u=u^1=-u^2$ satisfying
\[
|u(a^1,a^2)|\le\bar u<\infty
\quad\text{for all }(a^1,a^2)\in
\mathcal A^1\times\mathcal A^2.
\]
\end{assumption}

\begin{assumption}[Action spaces and payoff regularity]
\label[assumption]{ass:action-regularity}
Each player has action space $\mathcal A^i=[0,1]^{d_i}$.
For each $i\in\{1,2\}$, there exists $L_i<\infty$ such that
\[
|u^i(a^i,a^{-i})-u^i(a^{i\prime},a^{-i})|
\le L_i\|a^i-a^{i\prime}\|_\infty
\]
for all $a^i,a^{i\prime}\in\mathcal A^i$ and
$a^{-i}\in\mathcal A^{-i}$.
\end{assumption}

We begin by showing a bound on how close a QRE solution is to Nash as a function of regularization strength $\alpha$. Over the course of training, we anneal the QRE temperature $\alpha$, because low-temperature QREs approximate Nash equilibria, as is also established in \citet{gemp2024approximating} for finite-action games.

\begin{lemma} \label[lemma]{lem:qre-nashconv}
Under \cref{ass:bounded-game,ass:action-regularity}, let $\alpha\in(0,1]$.
If $\pi_\alpha^*$ constitutes an $\alpha$-QRE i.e.
\begin{equation*}
\pi_\alpha^{i*} \in \argmax_{\pi^i} \min_{\pi^{-i}} \alpha g_i(\pi^i) + u^i(\pi^i,\pi^{-i}) \, \forall i \in \mathcal{N}\, ,
\end{equation*}
then the suboptimality of $\alpha$-QRE solution $\pi_\alpha^*$ in the unregularized game can be bounded as:
\[
\textsc{NashConv}(\pi_\alpha^*) \le \alpha \sum_{i \in \mathcal{N}} \left[L_i + d_i \log(1/\alpha)\right]\, .
\]
\end{lemma}

To relate proximity to a QRE to deviation incentives, we use the Bregman divergence induced by the sum of negative entropies $B_\psi$. For joint policies admitting densities with respect to fixed reference measures, this divergence is
\begin{equation*}
B_\psi(\pi^* ; \pi ) = \sum_{i \in \mathcal{N}} \KL(\pi^{i*} \| \pi^i )\,.
\end{equation*}

\begin{theorem} \label{thm:qre-distance-nashgap}
Under \cref{ass:bounded-game,ass:action-regularity}, let $0<\alpha\le1$ and let $\pi^*_\alpha$ be an entropy-regularized $\alpha$-QRE. Let $\pi$ be an admissible joint policy profile such that $\pi$ and $\pi^*_\alpha$ admit densities and $\pi_\alpha^{i*}\ll\pi^i$ for each $i\in\mathcal{N}$. Then
    \[
    \textsc{NashConv}(\pi) \le \alpha \sum_{i \in \mathcal{N}} \left[L_i + d_i \log(1/\alpha)\right] + 2\bar{u}\sqrt{B_\psi(\pi^*_\alpha; \pi)}
    \]
\end{theorem}

\Citet{sokota2022unified} establish linear convergence of MMD to QREs in finite games, measured through Bregman divergence. Motivated by this measure, we bound the deviation incentives of policies that approximate an entropy-regularized QRE in continuous-action two-player zero-sum normal-form games. Our bound separates the contribution of entropy regularization from the approximation error measured by Bregman divergence, quantifying how proximity to a QRE translates to an approximate Nash solution.

\section{Experimental Results} \label{sec:result}

Common practice when extending a particular learning method to continuous action spaces is to parameterize the policy output as a Gaussian distribution (\cref{sec:related-work}). While this may be sufficient for games with dominant deterministic policies or even games constructed to admit optimal Gaussian policy parameterizations, we show that these Gaussian parameterizations can fail in simple game constructions outlined below. We demonstrate the \emph{necessity} of sufficiently expressive stochastic policy parameterizations for two-player zero-sum games such as the normalizing flows we employ.

\subsection{Normal Form Games}

\subsubsection{NFG Domains}
\begin{figure}[t]
  \centering
  \includegraphics{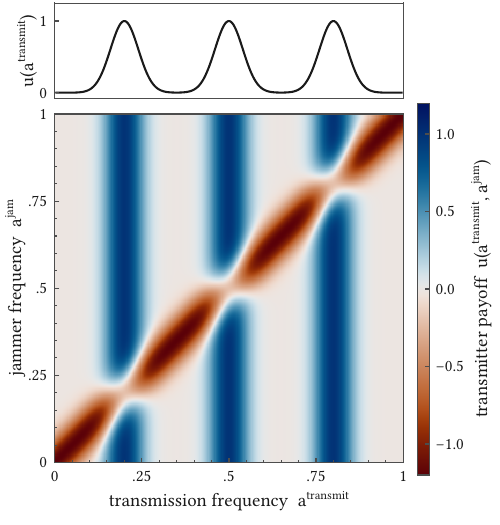}
  \caption{Top: transmission quality without jamming. Heatmap indicates transmitter payoff accounting for transmission frequency quality and jamming interference.}
  \label{fig:freqjam-utility}
\end{figure}

For the normal form game (NFG) setting, we consider two related domains: a frequency jamming game and a time-frequency jamming game. Both games consider a transmitter and a jammer player with diametrically opposed objectives. The transmitter wishes to transmit a signal over frequency space, where certain frequency bands have higher quality than others. 3 high quality frequency centers are placed equally spaced along a normalized frequency domain $f \in [0,1]$, decaying as a Gaussian with distance away from the highest quality frequency. The goal of the transmitter is to maximize the transmission quality. Conversely, the jammer wishes to minimize the transmission quality.
The utility function $u(a^{\text{transmit}}, a^{\text{jam}})$ is depicted in \cref{fig:freqjam-utility} with transmission quality barring any jamming depicted on top of the heatmap.

\begin{figure}[t]
  \centering
  \includegraphics{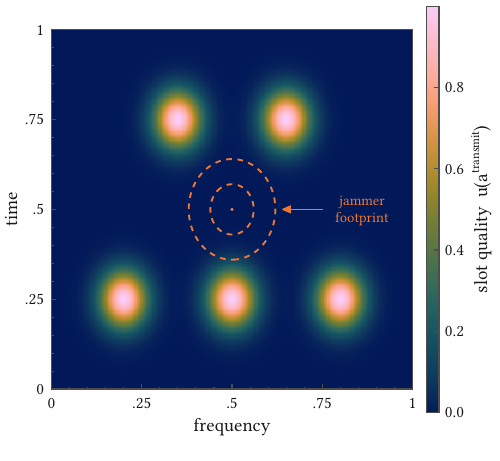}
  \caption{Transmission quality for time-frequency domain for the time-frequency jamming game. Lighter regions indicate higher quality transmission regions for the transmitting players, not accounting for jammer interference.}
  \label{fig:tfjam-utility}
\end{figure}

The second related domain we consider is the time-frequency jamming game (\cref{fig:tfjam-utility}), which is identical to the frequency jamming game in objective, but differs in that players must now not only consider a frequency, but also a time to transmit/jam. This raises the action space from 1 dimension to 2 dimensions. The quality slots for the transmitter also vary with time.

We approximate best responses by choosing the action on a discretized action grid that maximizes utility against the opponent policy. These responses give an estimate of $\textsc{NashConv}$ (\cref{eq:nashconv}).

\subsubsection{NFG Results}

\begin{figure}[t]
  \centering
  \includegraphics{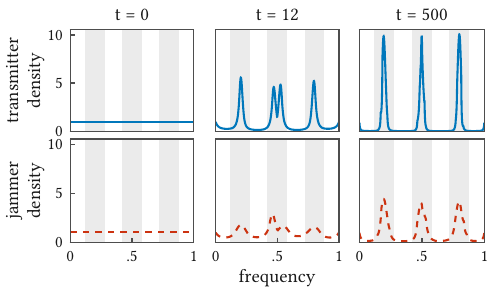}
  \caption{Learned policy densities over $t$ MMD iterations for both the transmitter and jammer for the frequency jamming game. Grey bands indicate 95\% intervals for Gaussian high-quality transmission zones.}
  \label{fig:freqjam-density}
\end{figure}

\Cref{fig:freqjam-density} depicts the successive construction of policy densities for the frequency jamming game. The learned densities for both the transmitter and jammer develop into a trimodal continuous distribution: one mode corresponding to each of the high-quality transmission bands. A mixture of $\ge 3$ Gaussians could also represent this multimodality, but the point of the proposed method is to be \emph{agnostic} to how many modes a QRE solution to a continuous-action Markov game might require or what shape the QRE might take. Flow MMD is able to capture the multimodality required by the game without the need to specify this multimodality a priori.

\begin{figure}[h]
  \centering
  \includegraphics{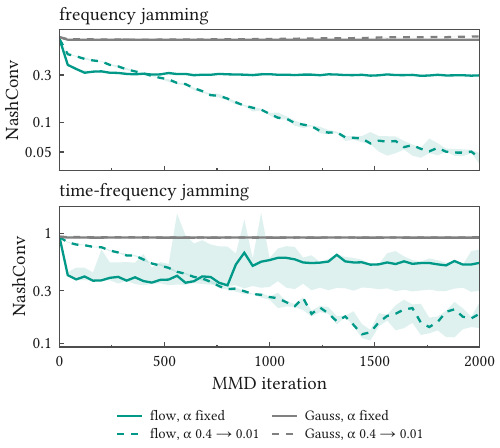}
  \caption{Comparing $\textsc{NashConv}$ for MMD on NFG benchmarks. 3 seeds used for each trajectory. Shaded bounds represents maximum and minimum of 3 seeds while the solid line indicates the median.}
  \label{fig:tau-schedule}
\end{figure}

\Cref{fig:tau-schedule} compares Flow and Gaussian MMD with fixed and annealed QRE temperature $\alpha$. Both Flow MMD variants achieve lower estimated $\textsc{NashConv}$ than their Gaussian counterparts in both games, consistent with their ability to represent multimodal policies.

\subsection{Markov Game}

\subsubsection{MG Domains}
For evaluation in Markov games, we again consider two related experimental domains: single goal Dubin and multigoal Dubin. Both environments consider two players: an attacker and a defender. Both players navigate the environment via Dubins path dynamics~\cite{dubins1957curves} where each player's state consists of position $x,y$ and heading angle $\theta$. The dynamics equations are given by:
\[
  \dot{x} = V\cos(\theta), \,
  \dot{y} = V\sin(\theta), \, 
  \dot{\theta} = u \, .
\]
Each player has control over both turn rate $u$ \emph{and} speed $V$.

\begin{figure}[h]
  \centering
  \includegraphics{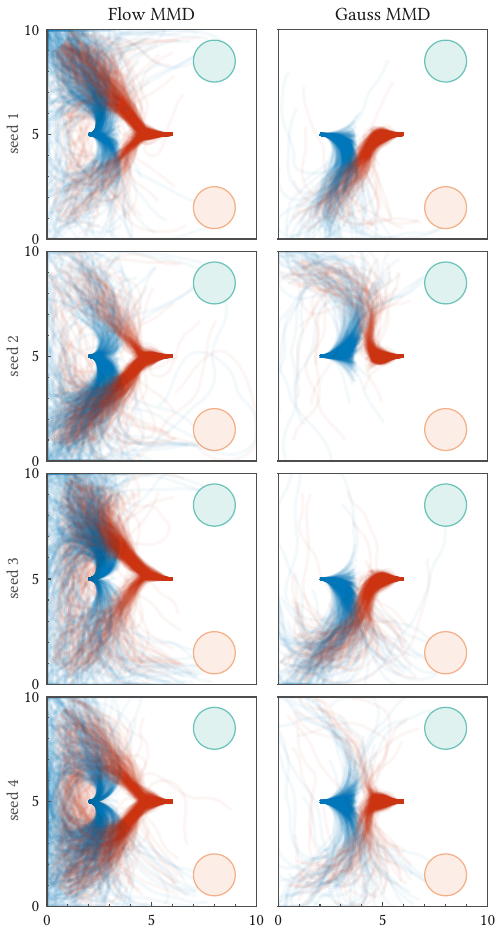}
  \caption{Self-play trajectory comparison between Flow and Gauss MMD}
  \label{fig:burst}
\end{figure}

Each environment contains goal regions that the attacker is rewarded for reaching. Should the attacker successfully navigate to a goal region, the attacker wins the game, and the defender loses. Conversely, should the defender tag the attacker before the attacker is able to navigate to a goal region, the defender wins and the attacker loses. As the name suggests, the single goal Dubin environment contains just one goal for the attacker in the center of the map, while multigoal dubin contains two goals distributed on the far right of the map at the very top and bottom, depicted in \cref{fig:burst}.

\subsubsection{MG Results}

Although trained with and evaluated over initial states sampled uniformly over the full state space of the problem, we find an instantiation of the problem where the defender stands in the path of the attacker's goals to be of particular interest. 
Qualitatively, this resembles matching pennies: a two-player zero-sum NFG where one player chooses heads or tails, and if the second player matches the first player's choice, that second player wins.
Analogously, for this scenario, should the attacker choose one direction to move in and the defender choose that very same direction, the attacker is at a disadvantage and the defender at an advantage. 
Should the defender choose wrong, the attacker may be able to slip past and get to a goal. 
We find a similar pattern emerge for Flow MMD, where the trajectory distribution splits in a bimodal fashion where the two modes correspond to turning left and turning right for both the attacker and defender.
We observe over 4 independent training seeds that this behavior is quite stable for Flow MMD, seeing as all 4 seeds learn roughly the same behavior in this head-on scenario.
In contrast, there is no such consensus reached between 4 seeds of Gauss MMD. 
Intuitively, for the Gaussian case, there is always an incentive to deviate: should the defender commit fully to turning one direction, the attacker would naturally just turn in the opposite direction, and a single Gaussian cannot directly represent the same bimodal action distribution.

\begin{table}[t]
  \centering
  \caption{\textbf{Cross-play, single-goal Dubin pursuit.} Attacker reward; $\pm$ denotes standard error.}
  \label{tab:crossplay-dubin}
  \begin{tabular}{lcc}
    \toprule
    & \multicolumn{2}{c}{Defender} \\
    \cmidrule(lr){2-3}
    Attacker & Flow MMD & Gauss MMD \\
    \midrule
    Flow MMD & $+0.122 \pm 0.011$ & $+0.882 \pm 0.005$ \\
    Gauss MMD & $-0.140 \pm 0.011$ & $+0.760 \pm 0.007$ \\
    \bottomrule
  \end{tabular}
\end{table}

\begin{table}[t]
  \centering
  \caption{\textbf{Cross-play, two-goal Dubin pursuit.} Attacker reward; $\pm$ denotes standard error.}
  \label{tab:crossplay-multigoal-dubin}
  \begin{tabular}{lcc}
    \toprule
    & \multicolumn{2}{c}{Defender} \\
    \cmidrule(lr){2-3}
    Attacker & Flow MMD & Gauss MMD \\
    \midrule
    Flow MMD & $+0.340 \pm 0.009$ & $+0.350 \pm 0.009$ \\
    Gauss MMD & $+0.287 \pm 0.010$ & $+0.299 \pm 0.010$ \\
    \bottomrule
  \end{tabular}
\end{table}

From the head-to-head cross-play in \cref{tab:crossplay-dubin,tab:crossplay-multigoal-dubin}, we find that Gauss MMD self-play attacker values are overly optimistic i.e. for the single goal case (\cref{tab:crossplay-dubin}), Gauss MMD expects to get $+0.760$ as the attacker, but this falls to $-0.140$ when facing a Flow MMD defender. Similarly, the Gauss MMD defender expects to get $-0.760$ as a defender, but this falls further to $-0.882$ when faced with the Flow MMD attacker. Similar, but less pronounced results hold for the multigoal case (\cref{tab:crossplay-multigoal-dubin}).

In contrast, the Flow MMD yields stronger performance than expected in self-play when pitted against Gauss MMD for both attacker and defender positions in both benchmark environments.

\begin{figure}[t]
  \centering
  \includegraphics{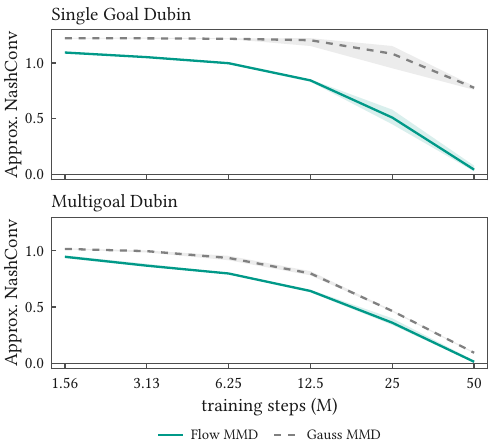}
  \caption{Approximate \textsc{NashConv} of Flow and Gauss MMD on fully continuous Markov game benchmarks over 50M training steps.}
  \label{fig:mg-nashconv}
\end{figure}

\Cref{fig:mg-nashconv} compares estimated \textsc{NashConv} at logarithmically spaced checkpoints. Fixing the opponent gives a continuous best-response MDP. We use approximate responses, yielding lower bounds on deviation incentives and hence on \textsc{NashConv}, subject to evaluation error.
For this purpose we employ proximal policy optimization (PPO) trained for $10$M steps with a Gaussian policy parameterization to exploit the Flow and Gauss MMD checkpoints. Unlike the full game, the best-response MDP admits a deterministic optimal policy, motivating a Gaussian PPO policy with decaying entropy; finite training may still yield an imperfect response.
Because PPO may miss effective responses, we supplement it with heuristic policies for these pursuit-evasion games. Some example attacker heuristic policies act uniformly randomly, work to purely avoid the defender, ignore the defender and move straight to the goal, or implement some combination of these. Example defender heuristic policies include the uniform random policy, purely pursuing the attacker, or blocking a goal by steering towards the midpoint of the attacker position and the closest goal. The reported \textsc{NashConv} then uses the approximate best response out of the trained PPO policy, all heuristic policies, and the trained MMD policies that yields the highest utility, thereby giving the best approximate lower bound for \textsc{NashConv}.

In both MGs we find that Flow MMD outperforms Gauss MMD by consistently demonstrating lower \textsc{NashConv}. We would expect the gap between flow and Gauss MMD to be greater in the multigoal problem due to an assumed necessity to bifurcate trajectories when committing to either goal. One possible explanation is that the two goals give the attacker more opportunities to go straight to a goal relative to the single goal problem, reducing the need for any multimodality in the policy.

\section{Conclusion} \label{sec:conclusion}
We propose Flow MMD, combining a sample-based magnetic mirror descent objective with normalizing flow policies to learn flexible mixed strategies in continuous-action two-player zero-sum (2p0s) games.
We show theoretically that solving for entropy regularized equilibria can yield solutions with small Nash deviation incentives for continuous normal form 2p0s games. Then we demonstrate empirically that these methods produce solutions with low exploitability in both normal form games and fully continuous Markov games. Empirically, we find that Flow MMD achieves lower estimated exploitability and favorable head-to-head performance compared with MMD using Gaussian policies across the normal form and fully continuous Markov games studies. Establishing convergence \emph{rates} for flow policies in continuous-action Markov games remains an important direction for future work.

\balance


\bibliographystyle{ACM-Reference-Format} 
\bibliography{references}


\onecolumn
\appendix

\section{Supplementary Proofs}
\begin{restatement}{Lemma}{lem:qre-nashconv}
Under \cref{ass:bounded-game,ass:action-regularity}, let $\alpha\in(0,1]$.
If $\pi_\alpha^*$ constitutes an $\alpha$-QRE i.e.
\begin{equation*}
\pi_\alpha^{i*} \in \argmax_{\pi^i} \min_{\pi^{-i}} \alpha g_i(\pi^i) + u^i(\pi^i,\pi^{-i}) \, \forall i \in \mathcal{N}\, ,
\end{equation*}
then the suboptimality of $\alpha$-QRE solution $\pi_\alpha^*$ in the unregularized game can be bounded as:
\[
\textsc{NashConv}(\pi_\alpha^*) \le \alpha \sum_{i \in \mathcal{N}} \left[L_i + d_i \log(1/\alpha)\right]\, .
\]
\end{restatement}
\begin{proof}
Take $f_i(a) = \mathbb{E}_{a^{-i} \sim \pi_{\alpha}^{-i*}}\left[u^i(a^i, a^{-i})\right].$
By Lipschitz continuity, we have
\[
f_i(a) - f_i(a') \le L_i \|a - a'\|_\infty \, .
\]
We can then define deviation incentive in terms of some best response action $a_i^* \in \argmax_{a \in \mathcal{A}^i} f_i(a)$:
\[
\delta^i(\pi_{\alpha}^*) = f_i(a_i^*) - \mathbb{E}_{a^i \sim \pi_{\alpha}^*}\left[f_i(a)\right]\, .
\]
Suppose we then replace best response $a_i^*$ with a uniform density surrounding $a_i^*$. Specifically, we choose, for some $0 < r \le 1$,
\[
S_i(r) = \{a \in [0,1]^d : \|a - a_i^*\|_\infty \le r\}\, ,
\]
and define density $\nu_{i,r}$ as uniform over this set i.e. $\nu_{i,r} = \mathcal{U}(S_i(r))$.
Each action in the support of $\nu_{i,r}$, is within distance $r$ of the best response. Therefore, with Lipschitz continuity, the utility of every action in the support of $\nu_{i,r}$ is within $L_i r$ of the best response utility. In expectation, we have
\begin{equation} \label{eq:unif-r-lipschitz}
\mathbb{E}_{a \sim \nu_{i,r}}\left[f_i(a)\right] \ge f_i(a_i^*) - L_i r \, .
\end{equation}
The volume of $S_i(r)$ can be lower bounded as
\[
\operatorname{Vol}(S_i(r)) \ge r^{d_i},
\]
allowing us to lower bound entropy of $\nu_{i,r}$ with
\[
g_i(\nu_{i,r}) = \log \operatorname{Vol}(S_i(r)) \ge \log r^{d_i} \, .
\]
Any density on the unit box has entropy \emph{at most} $0$, therefore
\begin{equation} \label{eq:box-max-entropy}
g_i(\pi_{\alpha}^{i*}) - g_i(\nu_{i,r}) \le 0 - \log r^{d_i} = d_i \log(1/r)\, .    
\end{equation}
By definition of $\pi_{\alpha}^{i*}$ being a maximizer of the regularized QRE objective, we have
\begin{equation} \label{eq:qre-max-relation}
\mathbb{E}_{\pi_\alpha^{i*}}[f_i] + \alpha g_i(\pi_\alpha^{i*}) \ge \mathbb{E}_{\nu_{i,r}}[f_i] + \alpha g_i (\nu_{i,r}) \,.    
\end{equation}
This finally gives us
\begin{align*}
    \delta^i(\pi_{\alpha}^*) &= f_i(a_i^*) - \mathbb{E}_{a^i \sim \pi_{\alpha}^*}\left[f_i(a)\right] \quad & \\
    &\le \mathbb{E}_{\nu_{i,r}}[f_i] + L_i r - \mathbb{E}_{a^i \sim \pi_{\alpha}^*}\left[f_i(a)\right] \quad & \text{\cref{eq:unif-r-lipschitz}} \\
    &\le \mathbb{E}_{\pi_\alpha^{i*}}[f_i] + \alpha g_i(\pi_\alpha^{i*}) - \alpha g_i (\nu_{i,r}) + L_i r - \mathbb{E}_{a^i \sim \pi_{\alpha}^*}\left[f_i(a)\right] & \text{\cref{eq:qre-max-relation}} \\
    &\le L_i r + \alpha d_i \log(1/r) & \text{\cref{eq:box-max-entropy}}
\end{align*}
Summing over all $\delta^i$ and taking $r = \alpha$ yields the result.
\end{proof}

\begin{lemma} \label[lemma]{lem:sqrt-ab}
\[
\sqrt{a} + \sqrt{b} \le \sqrt{2(a + b)}\, \quad \forall a,b \ge 0
\]
\end{lemma}
\begin{proof}
    \begin{align*}
        (\sqrt{a} - \sqrt{b})^2 &\ge 0 \\
        a + b - 2\sqrt{ab} &\ge 0 \\
        a + b &\ge 2\sqrt{ab} \\
    \end{align*}
    So,
    \begin{align*}
    (\sqrt{a} + \sqrt{b})^2 &= a + b + 2\sqrt{ab} \\
    (\sqrt{a} + \sqrt{b})^2 &\le 2(a + b) \\
    \sqrt{a} + \sqrt{b} &\le \sqrt{2(a + b)} \\
    \end{align*}
\end{proof}

\begin{lemma}[Nash-gap bound] \label[lemma]{lem:nashgap}
Under \cref{ass:bounded-game}, let $\pi$ and $\pi^*$ be any two admissible joint policy profiles admitting densities. Assume $\pi^{i*}\ll\pi^i$ for each $i\in\mathcal{N}$. Then
\[
\textsc{NashConv}(\pi) \le \textsc{NashConv}(\pi^*) + 2\bar{u}\sqrt{B_\psi(\pi^*; \pi)} \, .
\]
\end{lemma}
\begin{proof}
    By the definition of $\textsc{NashConv}$ and the zero-sum property,
    \[
    \textsc{NashConv}(\pi) - \textsc{NashConv}(\pi^*) = \left[\sup_{\pi^{1\prime}} V^1(\pi^{1\prime},\pi^2) - \sup_{\pi^{1\prime}} V^1(\pi^{1\prime},\pi^{2*})\right] + \left[\inf_{\pi^{2\prime}} V^1(\pi^{1*},\pi^{2\prime}) - \inf_{\pi^{2\prime}} V^1(\pi^1,\pi^{2\prime})\right]
    \]
    Taking $\sup f - \sup g \le \sup(f - g), \inf f - \inf g \le \sup(f - g)$, we get
    \[
    \textsc{NashConv}(\pi) - \textsc{NashConv}(\pi^*) \le \sup_{\pi^{1\prime}}\left[ V^1(\pi^{1\prime},\pi^2) -  V^1(\pi^{1\prime},\pi^{2*})\right] + \sup_{\pi^{2\prime}} \left[V^1(\pi^{1*},\pi^{2\prime}) - V^1(\pi^1,\pi^{2\prime})\right] \, .
    \]
    For any fixed $\pi^{1\prime}$, its expected payoff against fixed action $b$ is given by
    \[
    u_{\pi^{1\prime}}(b) = \int u(a,b)\pi^{1\prime}(da)\,,
    \]
    which satisfies $|u_{\pi^{1\prime}}(b)|\le \bar{u}\,\forall b$ by boundedness of the payoff kernel.
    Consequently,
    \begin{align*}
    |V^1(\pi^{1\prime}, \pi^2) - V^1(\pi^{1\prime}, \pi^{2*})| &= \left|\int u_{\pi^{1\prime}}(b)(\pi^2(b) - \pi^{2*}(b))\,db\right| \\
    &\le \bar{u}\int\left|\pi^2(b) - \pi^{2*}(b)\right|\,db \\
    &= \bar{u}\|\pi^2 - \pi^{2*}\|_1 \, .
    \end{align*}
    With equivalent reasoning,
    \[
    |V^1(\pi^{1*}, \pi^{2\prime}) - V^1(\pi^1, \pi^{2\prime})| \le \bar{u} \|\pi^1 - \pi^{1*}\|_1 \, .
    \]
    These inequalities hold for all $\pi^{1\prime}, \pi^{2\prime}$, so
    \[
    \textsc{NashConv}(\pi) - \textsc{NashConv}(\pi^*) \le \bar{u}\left(\|\pi^1 - \pi^{1*}\|_1 + \|\pi^2 - \pi^{2*}\|_1\right) \, .
    \]
    By Pinsker's inequality, for two measures $C,D$ with densities $c,d$ respectively, we have
    \[
    \|c - d\|_1 \le \sqrt{2\KL(C \| D)}\,
    \]
    yielding
    \[
    \textsc{NashConv}(\pi) - \textsc{NashConv}(\pi^*) \le \bar{u}\left(\sqrt{2\KL(\pi^{1*} \| \pi^1)} + \sqrt{2\KL(\pi^{2*} \| \pi^2)}\right) \, .
    \]
    Because KL divergence is a non-negative quantity, using \cref{lem:sqrt-ab} we get
    \[
    \textsc{NashConv}(\pi) - \textsc{NashConv}(\pi^*) \le 2\bar{u}\sqrt{\KL(\pi^{1*} \| \pi^1) + \KL(\pi^{2*} \| \pi^2)} \, .
    \]
    Substituting the definition of $B_\psi(\pi^*;\pi)$ yields
    \[
    \textsc{NashConv}(\pi) \le \textsc{NashConv}(\pi^*) + 2\bar{u}\sqrt{B_\psi(\pi^*; \pi)} \, .
    \]
\end{proof}

\begin{restatement}{Theorem}{thm:qre-distance-nashgap}
Under \cref{ass:bounded-game,ass:action-regularity}, let $0<\alpha\le1$ and let $\pi^*_\alpha$ be an entropy-regularized $\alpha$-QRE. Let $\pi$ be an admissible joint policy profile such that $\pi$ and $\pi^*_\alpha$ admit densities and $\pi_\alpha^{i*}\ll\pi^i$ for each $i\in\mathcal{N}$. Then
    \[
    \textsc{NashConv}(\pi) \le \alpha \sum_{i \in \mathcal{N}} \left[L_i + d_i \log(1/\alpha)\right] + 2\bar{u}\sqrt{B_\psi(\pi^*_\alpha; \pi)}
    \]
\end{restatement}
\begin{proof}
    By \cref{lem:qre-nashconv},
    $\textsc{NashConv}(\pi^*_\alpha)\le\alpha\sum_{i\in\mathcal{N}}\left[L_i+d_i\log(1/\alpha)\right]$.
    Combining this with \cref{lem:nashgap}, substituting arbitrary policy $\pi^*$ for $\alpha$-QRE policy $\pi^*_\alpha$, yields the result.
\end{proof}

\end{document}